\documentclass[ aps,
                pra,
                showpacs,
                amssymb,
                nofootinbib,
                superscriptaddress,
                twocolumn,
                10pt,
                longbibliography]{revtex4-2}

\usepackage{amsmath, amssymb, amsfonts, mathrsfs, amsthm, mathtools}
\usepackage{dsfont}
\usepackage{upgreek}
\usepackage{thmtools}      

\usepackage{etoolbox}
\makeatletter
\AtBeginDocument{%
  \patchcmd{\section}{\centering}{\raggedright}{}{\PackageWarning{patch}{section align}}%
  \patchcmd{\section}{0.8cm}{0.4cm}{}{\PackageWarning{patch}{section skip before}}%
  \patchcmd{\section}{0.5cm}{0.2cm}{}{\PackageWarning{patch}{section skip after}}%
}
\makeatother

\usepackage[dvipsnames]{xcolor}
\definecolor{accent}{HTML}{38A9D1}

\usepackage{tikz}
\usetikzlibrary{matrix}
\usepackage[colorlinks=true,
linkcolor=red!70!black,
citecolor=accent!70!black,
urlcolor=accent!70!black]
{hyperref}

\DeclareMathOperator{\tr}{tr}
\newcommand{\one}{\mathbb I}

\newcommand{\swap}{\mathbb{F}}
\newcommand{\SSS}{\mathbb{S}}
\newcommand{\AAA}{\mathbb{A}}

\newcommand{\bra}[1]{\mathinner{\langle #1|}}
\newcommand{\ket}[1]{\mathinner{|#1\rangle}}
\newcommand{\braket}[2]{\mathinner{\langle #1|#2\rangle}}
\newcommand{\ketbra}[2]{\mathinner{|#1\rangle\langle#2|}}
\newcommand{\dyad}[1]{| #1\rangle \langle #1|}
\newcommand{\ot}[0]{\otimes}

\newcommand{\C}{\mathds{C}}

\newcommand{\HH}{\mathcal{H}}

\newtheorem{theorem}{Theorem}
\newtheorem{lemma}[theorem]{Lemma}

\newtheorem{cor}[theorem]{Corollary}

\newcommand{\nn}{\nonumber}

\definecolor{darkgreen}{RGB}{50,190,50}

\begin{document}
\title[All the linear entropies of three quantum systems]
{All the linear entropies of three quantum systems}

\author{Simon Morelli}
\email{simon.morelli@tuwien.ac.at}
\affiliation{Technische Universit{\"a}t Wien, Atominstitut \& Vienna Center for Quantum Science and Technology (VCQ),  Stadionallee 2, 1020 Vienna, Austria}

\author{Felix Huber}
\email{felix.huber@ug.edu.pl}
\affiliation{
Institute of Informatics,
Faculty of Mathematics, Physics and Informatics,
University of Gdańsk,
Wita Stwosza 57, 80-308 Gdańsk, Poland
}

\date{\today}

\begin{abstract}
Given a multipartite quantum systems, 
what are the allowed quantum entropies 
of its marginals?
This question has a long history, 
in particular for the von~Neumann entropy in form of the entropy cone. 
For three-party systems, we characterize the polytope formed by the (convex hull of) linear entropies 
by deriving a complete set of inequalities.
In the process we also establish 
new operator inequalities for 
positive-semidefinite matrices.
\end{abstract}

\maketitle

\section{Introduction}
Finding a complete set of entropy inequalities for multipartite quantum systems is a long-standing topic of research~\cite{Araki70,LiebRusskai73,Pippenger03,LindenWinter05,CadneyLindenWinter12, Bao_2015}. 
For three-partite quantum systems, it has been shown that the set of all von~Neumann entropy inequalities are derived from strong subadditivity~\cite{Pippenger03},
forming a pointed polyhedral cone defined by 12 facets.
In turn, the question whether there exist genuine 4-party inequalities has only seen partial answers~\cite{LindenWinter05,CadneyLindenWinter12}.
Further results are known for generalized quantum entropies
such as linear, Rényi, Tsallis, max, min, and holographic entropies~\cite{Audenaert07,LindenMosonyiWinter13,CadneyHuberLindenWinter14,EltschkaHuberGuhneSiewert18,AppelHuberKlockl20,Morelli20,Morelli_2024,Bao_2015}.

In this work we focus on the first order approximation of the von~Neumann entropy, the so-called {\it linear entropy},
$\tau_{S} = 1 - \tr(\varrho_S^2)$.
It has a natural interpretation in terms of 
coincidence measurements in an orthonormal basis as the 
{\it purity} of a state, 
and has practical applications 
via randomized measurements and $2$-designs~\cite{Ekert_2002,van_Enk_2012, Elben_2022, PRXQuantum.4.020325, Du_2026, Cie_li_ski_2024},
while being also numerically easy to compute.
For the linear entropy the situation is unresolved already in the case of three-partite systems. 
Rains shadow inequalities~\cite{Rains98,Rains99,Rains00}, originally developed to provide bounds on quantum error correcting codes,  generate an exponentially large set of constraints: for all multipartite states and all $\emptyset \neq T \subseteq \{1, \dots, n\}$,
\begin{equation}\label{eq:rains_linent0}
    -\sum\limits_{S\subseteq\{1,\dots,n\}}(-1)^{|S\cap T|} \tau_S \ge 0\,.
\end{equation}

It is easy to see that the description of the convex hull of two-party linear entropies is given by Eq.~\eqref{eq:rains_linent0} and the bound $\tau\le1$.
In turn, the description for three-partite systems is incomplete,
and the aim of this paper is to provide such a complete description 
for all tripartite systems.

\begin{restatable}{thmA}{thmscalar}
\label{thm:thmA}
The convex hull of the closure of the 
set of three-partite 
linear entropy vectors 
is a polytope completely described by 
$\tau\le1$, Rains shadow inequalities~\eqref{eq:rains_linent0} with $n=3$, and:
\begin{align}
    \tau_{1}+\tau_{2}+\tau_{3}&\le \tau_{12}+\tau_{13}+\tau_{23}+\tau_{123}\,,\label{LEI3conj1}\\
    \tau_1+\tau_2+\tau_{123}&\le\tau_3+\tau_{12}+\tau_{13}+\tau_{23} \,,\label{LEI3conj2}\\
    2\tau_{1}&\le \tau_{12}+\tau_{13}+\tau_{23}\,,\label{LEI3conj3}\\
    2\tau_{123}&\le \tau_{12}+\tau_{13}+\tau_{23}\label{LEI3conj4}\,,
\end{align}
with permutations over party labels.
None of these inequalities is redundant, 
in the sense that each instance is a facet.
\end{restatable}

\noindent Eqs.~\eqref{LEI3conj1}
and \eqref{LEI3conj2} are equivalent under purification, as well as Eqs.~\eqref{LEI3conj3} and~\eqref{LEI3conj4}.
To our knowledge, \eqref{LEI3conj1}--\eqref{LEI3conj4} are new.

As second contribution, 
we show that all of the linear entropy inequalities described in Theorem~\ref{thm:thmA}, except Eq.~\eqref{LEI3conj4}, 
can be lifted to an operator inequality
in the Löwner order\footnote{The GHZ state violates a corresponding operator inequality.}.
For operator inequalities (and in contrast to the usage in linear entropies), we pad marginals with identity, i.e. $\varrho_{AB}$
stands for $\varrho_{AB} \ot \one_C$.

\begin{restatable}{thmA}{thmops}
\label{thm:thmB}
Let $\varrho = \varrho_{123}$ be a tripartite state
with arbitrary finite local dimensions. Then
the following inequalities in the Löwner order hold:
\label{thmA}
\begin{align}
\varrho_{12}+\varrho_{13}+\varrho_{23}+\varrho_{123}
&\preceq
\one+\varrho_1+\varrho_2+\varrho_3\,,\label{eq:opLEI31}\\
\varrho_{3}+\varrho_{12}+\varrho_{13}+\varrho_{23}
&\preceq
\one+\varrho_1+\varrho_2+\varrho_{123}\,,\label{eq:opLEI32}\\
\varrho_{12}+\varrho_{13}+\varrho_{23}&\preceq
\one+2\varrho_1\,.\label{eq:opLEI33}
\end{align}
where here $\varrho_{12} = \tr_{3}(\varrho) \ot \one_3$, etc.
\end{restatable}

Lifted operator inequalities of this type
were previously known only for Rains shadow~\cite{EltschkaHuberGuhneSiewert18}, immanant inequalities~\cite{huber2021matrixformsimmanantinequalities}, and the strong subadditivity~\cite{Kim_2012, Ruskai_2013}.
The proofs of Theorems~\ref{thm:thmA} and~\ref{thm:thmB} 
are in Sections~\ref{sec:proofA} and~\ref{sec:proofB}.

It is our hope that the set of
linear inequalities will inform and guide the development for a full characterization of systems containing more parties, 
including the characterization of the von Neumann entropy cone.

\section{Quantum entropies of subsystems}\label{sec:von_neumann}

\noindent {\bf Von Neumann entropy.} 
To motivate and set the linear inequalities~\eqref{LEI3conj1}--\eqref{LEI3conj4} into context, we shortly sketch the related inequalities for the von Neumann entropy, defined by
$
S(\varrho) = -\tr\bigl[\varrho\log_2(\varrho)\bigr].
$
The linear entropy 
$
    \tau(\varrho) = 1 - \tr(\varrho^2)
$
can then be understood as first order approximation of the von Neumann entropy~\footnote{Of course it is also naturally connected to the purity $\tr(\varrho^2)$.}.
While the von Neumann entropy captures the asymptotic statistics of idd copies, 
the linear entropy characterizes 
two-copy coincidence experiments.

For multipartite quantum systems, 
a natural question is how the entropies of the subsystems constrain each other.
Let $\varrho \in \mathcal L( \mathcal{H}_{1}\otimes\ldots\otimes\mathcal{H}_{n})$
be a density matrix. 
Its reduced density matrix
$\varrho_R = \tr_{R^c}(\varrho)$
describes the state 
on the subsystem $R\subseteq\{1, \dots, n\}$, 
where $R^c$ is the complement of $R$.
For simplicity, we will write the entropies of reduced systems as 
$S_R = S(\varrho_R)$
and 
$\tau_R = \tau(\varrho_R)$.

The following inequalities are known
for the von~Neumann entropy: 
The non-negativity (NN), the triangle inequality or Araki-Lieb inequality (AL), subadditivity (SA), weak monotonicity (WM) and strong subadditivity (SSA)~\cite{Araki70, LiebRusskai73},
\begin{align}
&\text{NN: } & 0 &\le S_1 \label{NN}\\
&\text{AL: } & S_1 &\le S_2 +S_{12} \label{AL}\\
&\text{SA: } & S_{12} &\le S_1+S_2 \label{SA}\\
&\text{WM: } & S_1+S_2 &\le S_{13}+S_{23} \label{WM}\\
&\text{SSA: } & S_{1}+S_{123} &\le S_{12}+S_{13}\label{SSA}\,.
\end{align}
Naturally, analogous inequalities with permuted subsystems hold.
All of these can be derived from the strong subadditivity: 
A purification with a fourth system shows that
WM is equivalent to SSA; the same holds for AL and SA.
Finally, it is easy to see that SSA implies SA. 
In this sense, all inequalities follow from SSA.
It has been shown that for 2 and 3 parties no independent inequality exists~\cite{Pippenger03}.
For 4 and more parties the existence of independent inequalities remains an open question and only constrained inequalities are known~\cite{LindenWinter05, CadneyLindenWinter12}. 

\smallskip
\noindent {\bf Linear entropy.} 
For the linear entropy, the situation is as follows.
It satisfies the analogues of NN, AL, SA~\cite{Audenaert07},
\begin{align}
    0&\le\tau_1 \,,\label{eq:linent_NN}\\
    \tau_{1}&\le\tau_2+\tau_{12}\,, \label{eq:linent_AL}\\
    \tau_{12}&\le\tau_{1}+\tau_{2} \label{eq:linent_SA}\ .
\end{align}
The situation differs with respect to the von Neumann entropy for three or more parties. 
It has been shown that strong subadditivity
does {\it not} hold for the linear entropy~\cite{PetzVirosztek15}. 
This leads to the search for genuinely multipartite inequalities of the linear entropy.
Rains derived in the context of quantum error correcting codes the so-called {\it shadow inequalities}.
\begin{theorem}[Rains \cite{Rains99,Rains00}]
\label{theorem:shadow_inequality}
Let $M$ and $N$ be two positive semi-definite Hermitian operators acting on an $n$-partite Hilbert space. Then for all $T\subseteq\{1,\dots,n\}$,
\begin{align}\label{eq:shadow_ineq}
    \sum\limits_{R\subseteq\{1,\dots,n\}}(-1)^{|R\cap T|}\tr[\tr_{R^c}(M)\tr_{R^c}(N)]\ge 0\,.
\end{align}
\end{theorem}
From this, Eq.~\eqref{eq:rains_linent0} follows immediately by setting $M=N=\varrho$
and with the convention that $\tau_\emptyset=0$.

For 3 parties the corresponding inequalities are~\cite{EltschkaHuberGuhneSiewert18},
\begin{align}
    \tau_{1}+\tau_{2}+\tau_{12}&\le \tau_{3}+\tau_{13}+\tau_{23}+\tau_{123}\,,\label{LEI31}\\
    \tau_{1}+\tau_{23}+\tau_{123}&\le \tau_{2}+\tau_{3}+\tau_{12}+\tau_{13}\,,\label{LEI32}\\
    \tau_{12}+\tau_{13}+\tau_{23}&\le \tau_{1}+\tau_{2}+\tau_{3}+\tau_{123}\,.\label{LEI33}
\end{align}
Here, inequality~(\ref{LEI31}) can be seen as a weak version of WM, and inequality~(\ref{LEI32}) 
as a weak version of the SSA. 
As before with SSA and WM, 
the two inequalities are equivalent by purification.
In turn, the third inequality~(\ref{LEI33}) is independent of both (\ref{LEI31}) and (\ref{LEI32}).
For three-qubit systems, 
a weaker symmetrized version of SSA
holds~\cite{WyderkaGuhne20},
\begin{align}\label{eq:WG}
    3 \tau_{123}+\tau_{1}+\tau_{2}+\tau_{3}\le 2\big(\tau_{12}+\tau_{13}+\tau_{23}\big).
\end{align}
Further inequalities for multipartite qubit systems were derived in Refs.~\cite{Shravan_2024,SerranoEnsastiga2026}.

Finally, let us mention non-linear inequalities.
While proving the subadditivity for Tsallis entropies, Audenaert~\cite{Audenaert07} showed a stronger result, that translates to the following 2 non-linear inequalities for the linear entropy (compare also~\cite{Rastegin_2011}), 
\begin{align}\label{eq:asymptotic_inequalities}
    \tau_{12}&\le 1-\left(\max\{0,\, \sqrt{1-\tau_{1}}+\sqrt{1-\tau_{2}}-1\}\right)^2\,,\\
    \tau_{12}&\ge \tau_{1}+\tau_{2}-2(1\pm\sqrt{1-\tau_{1}})(1\mp\sqrt{1-\tau_{2}})\,.\label{eq:asymptotic_inequalities2}
\end{align}
Both inequalities are tight over the set of all bipartite states,
see Appendix~\ref{app:asymptotic_inequalities} for more details.

We mention that dimension-dependent inequalities for the linear entropy have been found~\cite{AppelHuberKlockl20,Morelli20,Morelli_2024} and that non-linear inequalities for 
multipartite systems can also be found by semidefinite programming~\cite{Huber2025refutingspectral}. These are however not tight in general.
This shows the need for a characterization in terms of tight inequalities. The aim of this paper is to derive the complete set of linear inequalities 
on the linear entropies on three-partite systems.

\begin{figure}
    \includegraphics[width=0.7\columnwidth, trim={0 70pt 0 50pt}]{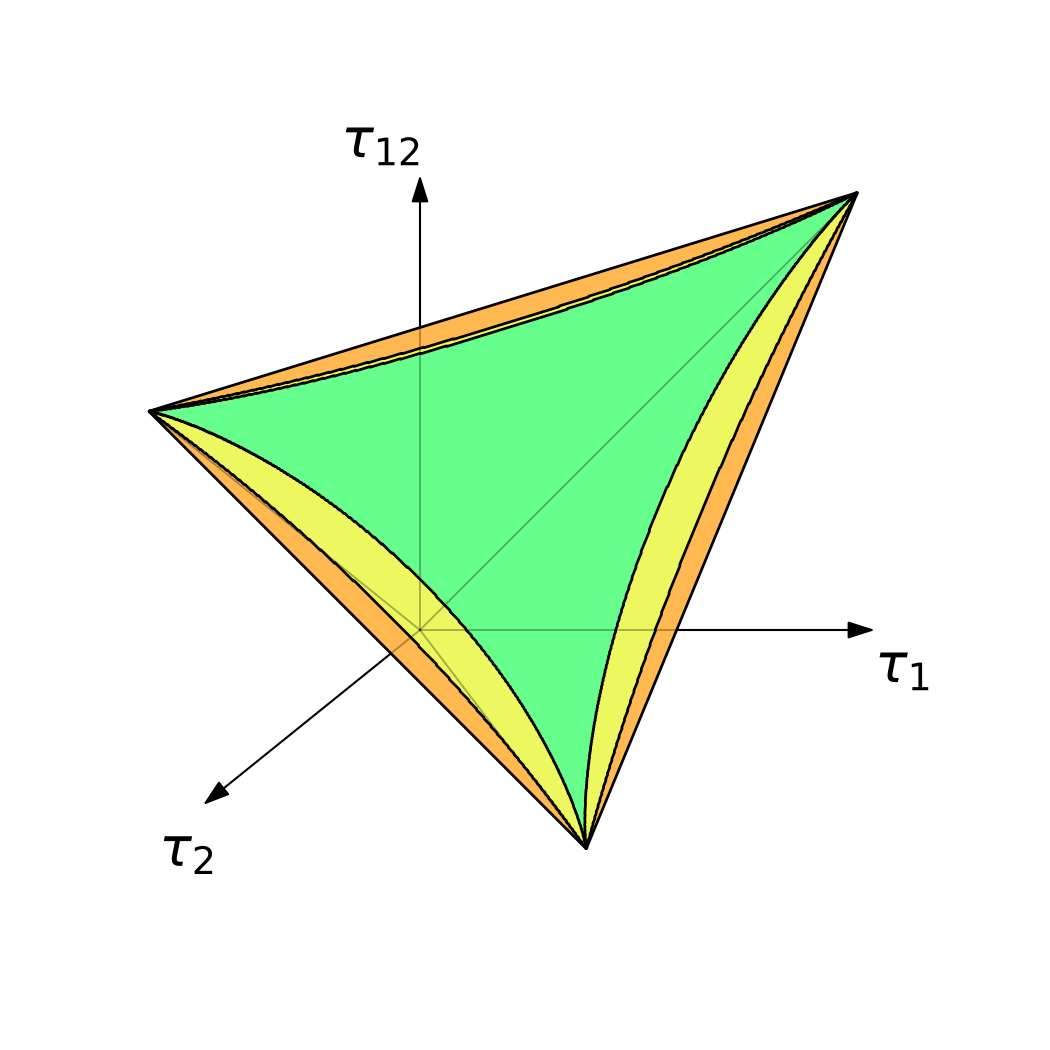}
    \caption{
    {\bf Schematic cross-section of the linear entropy set.} The entropic set for given local dimensions $d=2$ according to Refs.~\cite{Morelli20,Morelli_2024} is shown in green.
    The closure of the entropic set over all finite dimensions according to Eqs.~\eqref{eq:asymptotic_inequalities}--\eqref{eq:asymptotic_inequalities2} is shown in yellow. The convex hull of the entropic set described by Eqs.~\eqref{eq:linent_NN}--\eqref{eq:linent_SA} is shown in orange. For visualisation, the set is cut off at $\tau_1+\tau_2+\tau_{12}=1$.
    } \label{fig:entropy}
\end{figure}

\smallskip
\noindent {\bf Entropy sets.} 
We are now interested in the set of all entropies that multipartite quantum systems allow for.
Let us introduce the {\it von Neumann entropy cone} and {\it linear entropy set} respectively.
For a given quantum state $\varrho$, 
define its entropy vector as,
\begin{align}
    \mathcal{S}(\varrho) &= \big( S_R \big)_{R \subseteq 
    \{1, \dots, n\} }\,, \nonumber\\
    \mathcal{T}(\varrho) &= \big( \tau_R \big)_{R \subseteq 
    \{1, \dots, n\} } \,.
\end{align}
Denote the set of allowed entropy vectors of finite-dimensional $n$-partite systems 
by $\mathcal{S}_n$
and $\mathcal{T}_n$ respectively. Both sets lie in the positive orthant of $\mathbb{R}^{2^n-1}$.
The closure
$\bar{\mathcal{S}}_n$ of the entropy set
is a positive convex cone~\cite{Pippenger03}.
Since the linear entropy is bounded by $\tau\le1-1/d<1$, the set $\mathcal{T}_n$ is contained in the unit cube and its closure $\bar{\mathcal{T}}_n$ is compact.
In the following, the bounds $\tau\le1$ will be implicitly included in the set of inequalities.
In contrast to the entropy set $\bar{\mathcal{S}}_n$ of the von~Neumann entropy, $\bar{\mathcal{T}}_n$ is not convex, and thus one generally requires non-linear inequalities to fully describe it~\cite{Audenaert07,Rastegin_2011}, compare to Fig.~\ref{fig:entropy}.
In fact, the non-linear inequalities~\eqref{eq:asymptotic_inequalities}--\eqref{eq:asymptotic_inequalities2} completely characterize $\bar{\mathcal{T}}_2$, see also Appendix~\ref{app:asymptotic_inequalities}.
Since non-linear inequalities are hard to find, we focus on linear inequalities constraining $\bar{\mathcal{T}}_n$.
These can only describe
the convex hull of the closure of the set of
allowed linear entropy vectors, which from now on we denote by
\begin{equation}
    \mathfrak{L}_n 
    = \operatorname{conv}(\bar{\mathcal{T}}_n)\,.
\end{equation}

The shadow inequalities by Rains immediately give $2^n$ inequalities with coefficients~\cite{EltschkaHuberGuhneSiewert18}
\begin{equation}\label{eq:character}
    \chi_T(R) = (-1)^{|R\cap T|}\,.
\end{equation}
We note that $\chi_T(R)$ is the character of $S_2^n$ on the binary hypercube, satisfying
$
    \chi_R+\chi_T=\chi_{R\cap T}\,(\chi_{R\setminus T}+\chi_{T\setminus R})
$.
This can be used to derive "nice" inequalities with integer coefficients, in particular Eqs.~\eqref{eq:linent_AL}--\eqref{eq:linent_SA}, for 2 parties and Eqs.~\eqref{LEI31}--\eqref{LEI33} for 3 parties.
In particular, all Rains inequalities for $n$ parties can be obtained from the inequalities of $n+1$ parties
via the addition-of-character formula. Conversely, no inequality for $n+1$ parties can be obtained from an inequality of $n$ parties, see Appendix~\ref{app:Rains}.

Do the known linear inequalities following from Eq.~\eqref{eq:rains_linent0}
give a complete characterization of $\mathfrak{L}_3$?
For $n=2$ the description via known inequalities is complete, 
while for $n=3$ it is not. 
This can be seen in the following way: 
the known linear entropy inequalities describe a polytope, admitting a dual description via extreme points. 
To see that the description for $n=2$ is complete, 
we construct for every extreme point a corresponding entropy vector.
To see that the description is incomplete for $n=3$, 
notice that the extreme point $\left(1,1,1,0,0,0,1\right)$, not excluded by any inequality of the form \eqref{eq:rains_linent0}, violates every new entropy inequality in 
Eqs.~\eqref{LEI3conj1}--\eqref{LEI3conj4}.
Including these inequalities 
completes the description of~$\mathfrak{L}_3$, see Appendix~\ref{app:completion}.

\smallskip
\noindent {\bf Operator inequalities.} 
As Theorem~\ref{thm:thmB} considers operator inequalities in the Löwner order, let us shortly sketch the state of knowledge 
for multipartite states.
The shadow inequalities in Thm.~\ref{theorem:shadow_inequality} can be lifted to operator inequalities~\cite{EltschkaHuberGuhneSiewert18}~\footnote{
The derivation of this operator inequality is simple: 
Use self-duality of the positive cone, 
$A \succeq 0$ iff $\tr(AB)\geq 0$ for all $B \succeq 0$, and the defining property of the partial trace, 
$\tr[ M_{12} (N_1 \ot \one_2)] = \tr[\tr_2(M_{12}) N_1]$.
}. For any $M \succeq 0$,
    \begin{align}\label{eq:shadow_ineq_op}
    \sum\limits_{R\subseteq\{1,\dots,n\}}(-1)^{|R\cap T|} M_R \ot \one_{R^c} \succeq 0.
\end{align}
Furthermore, immanant inequalities 
and any positive element of symmetric group algebra 
$\C S_2^n$ can be lifted to linear inequalities in marginals~\cite{EltschkaHuberGuhneSiewert18, huber2021matrixformsimmanantinequalities, 10.1063/5.0028856, Rico_2024, yz86-vqk9}. In general, any multipartite witness on $\C S_k^n$ 
can be transformed into a non-linear marginal inequality of degree $k-1$.

\section{Proof ingredients}
We describe the ingredients that go into the proofs of 
Theorems~\ref{thm:thmA} and \ref{thm:thmB}.

\smallskip
\noindent {\bf Self-duality of the positive cone.}
First, a standard trick to prove operator inequalities:
one has
\begin{equation}
    M \succeq 0 \quad \iff \quad \tr(MN) \geq 0 \quad \text{for all} \quad N \succeq 0\,,
\end{equation}
which turns an operator expression into a bilinear scalar expression. 
To use it, we need the swap trick.
Let $\swap$ be the swap operator that exchanges two tensor factors,
$\swap \ket{v} \ot \ket{w} = \ket{w} \ot \ket{v}$. Then
\begin{align}
    \tr\big[ \swap \,(M \ot N) \big]   &= \tr(MN)\,.
\end{align}
A lesser-known property is~\cite{10.1063/5.0028856,Siewert_2022}
\begin{equation}
        \tr_1\big[\swap \,(M \ot N) \big] = MN\,,
\end{equation}
which for $N=\one$ simplifies to 
$\tr_1\big[\swap \,(M \ot \one) \big] = M$.

For multipartite systems, similar formulae hold: 
Let $T\subseteq\{1, \dots, n\}$.
Then define $\swap_T$ as the operator 
that exchanges the pairs of 
tensor factors $\HH \ot \HH$
that are indexed by $T$.
Then 
\begin{align}\label{eq:multi_swap}
    \tr\big[ \swap_T \,(M \ot N) \big]   
    &= \tr\big[ \tr_{T^c}(M) \tr_{T^c}(N) \big]\,,\nn\\
    \tr_{1} \big[\swap_T \,(M \ot N) \big] 
    &= 
    \big(\tr_{T^c}(M) \ot \one_{T^c}) N\,.
\end{align}
Here $T^c$ is the complement of $T \subseteq \{1, \dots, n\}$.
The latter simplifies to 
\begin{equation}
 \tr_{1}\big[\swap_T \,(M \ot \one) \big] = \tr_{T^c}(M) \ot \one_{T^c} = M_T  \,.
\end{equation}
Thus to prove an operator inequality in terms of quantum marginals, it suffices to prove that a corresponding operator is block-positive, 
and vice versa.

We will also need the projectors onto the symmetric and anti-symmetric subspaces,
\begin{equation}
    \SSS = \tfrac{1}{2}(\one + \swap)\,,\quad
    \AAA = \tfrac{1}{2}(\one - \swap)\,.
\end{equation}
They satisfy 
\begin{align}
    &\SSS^2 = \SSS\,, \quad &\AAA^2 = \AAA\,, \nn\\
    &\SSS + \AAA = \one\,,\quad
    &\SSS \AAA = \AAA\SSS = 0\,.
\end{align}
We denote by $\AAA_i = \tfrac{1}{2}(\one -\swap_i)$ 
and 
$\SSS_i = \tfrac{1}{2}(\one + \swap_i)$
the local projectors. All the $\swap_i$ commute,
and denoting $\swap_S = \prod_{i \in S} \swap_i$,
we have $\swap_S \swap_T = \swap_{(S\cup T) \backslash (S \cap T)}$.

\smallskip
\smallskip
\noindent {\bf Norm inequalities.}
We require several lemmata.
\begin{lemma}
[{\cite
[Thm.~2.4]{fu2026solution2copydistillabilitywerner},
\cite
[Cor.~4.3]{bharti2026twocopynondistillabilitywernerstates}
}]
\label{lem:R2}
Let $\ket{\psi} \in\mathcal H_1\otimes\mathcal H_2\otimes\mathcal H_1'\otimes\mathcal H_2'$ 
be a (normalized) state of Schmidt rank at most two along the cut $12|1'2'$. Then
\begin{equation}\label{eq:R2}
\langle\psi|\AAA_1\AAA_2|\psi\rangle 
=\frac{1}{4}\langle\psi|(\one-\swap_1)(\one-\swap_2)|\psi\rangle 
\leq\tfrac12 
\,.
\end{equation}
\end{lemma}
Equivalently, $\tfrac12\one-\AAA_1\AAA_2$ is non-negative on all vectors of Schmidt rank at most $2$, i.e. it is a
Schmidt-number witness. 

\begin{lemma}[Costa Rico, Wolf~\cite{Rico_2026}]\label{lem:A}
For every operator $M$ on $\mathcal H_A\otimes\mathcal H_B$ and and Schatten norm $\|M\|_p=(\tr M^p)^{1/p}$ with $p\ge1$,
\begin{equation}\label{eq:pt_norm}
\|M_A\|_p+\|M_B\|_p\leq\|M\|_p+\|M\|_1\,.
\end{equation}
\end{lemma}

\begin{cor}\label{cor:A}
For every operator $M$ on $\mathcal H_A\otimes\mathcal H_B$,
\begin{equation}\label{eq:A}
\|M_A\|_2^2+\|M_B\|_2^2\leq\|M\|_2^2+\|M\|_1^2 .
\end{equation}
\end{cor}
Note that each term is squared compared to Eq.~\eqref{eq:pt_norm}.
 
\begin{proof}

Lemma~\ref{lem:A} for $p=2$ reads,
\begin{equation}\label{eq:RicoWolf}
\|M_A\|_2+\|M_B\|_2\leq\|M\|_2+\|M\|_1 .
\end{equation}
To obtain the squared inequality, we follow the same steps as the proof of Theorem 2 in Ref.~\cite{Audenaert07}.
Note that the trace norm is non-increasing under a partial trace, and thus 
\begin{align}
    \|M_A\|_1 \leq \|M\|_1\,, \quad \|M_B\|_1 \leq \|M\|_1\,.
\end{align}
Combined with the one- vs.~two-norm inequality 
$\|M\|_2\leq \|M\|_1$, it holds
\begin{align}\label{eq:norm_max}
    \max(\|M_A\|_2,\|M_B\|_2)&\le\|M\|_1\,.
\end{align}

From Eqs.~\eqref{eq:RicoWolf} and~\eqref{eq:norm_max} follows that the vector $v=(\|M_A\|_2,\|M_B\|_2)$ is weakly majorized by $w=(\|M\|_1,\|M\|_2)$, i.e., $v\preceq w$. 
By Ky Fan's dominance theorem, e.g. Theorem IV.2.2 in Ref.~\cite{Bhatia97},
it holds for  every symmetric~\footnote{I.e. the norm remains invariant under reordering and sign change of the vector entries.} norm
on $\mathbb R^2$ that $\|v\|\le\|w\|$. 
The claim follows
with the Euclidean norm.
\end{proof}

\begin{lemma}[Super-fidelity bound~\cite{miszczak2008subsuperfidelityboundsquantum}]\label{lem:SF}
For all density matrices $\varrho,\sigma$ on the same space,
\begin{equation}\label{eq:SF}
\mathcal F(\varrho,\sigma)\leq\tr(\varrho\,\sigma)+\sqrt{\bigl(1-\tr\varrho^2\bigr)\bigl(1-\tr\sigma^2\bigr)} ,
\end{equation}
where $\mathcal F(\varrho,\sigma)=\|\sqrt\varrho\sqrt\sigma\|_1^2$ is the {\it fidelity}.
\end{lemma}

\begin{lemma}[Joint Schmidt decomposition~\cite{Eltschka_2020}]
\label{lem:JS}
    Let $\ket{\phi}, \ket{\psi}$
    be bipartite pure states. Then
    \begin{align}
        \tr\Big[ 
        \tr_1 \dyad{\phi} \cdot
        \tr_1 \dyad{\psi}
        \Big] &=
        \tr\Big[ 
        \tr_2 \ketbra{\phi}{\psi} \cdot 
        \tr_2 \ketbra{\psi}{\phi}
        \Big]\,, \nn\\
         \tr\Big[ \big(\tr_1 \ketbra{\phi}{\psi} \big)^2 \Big]
        &= \tr\Big[ \big(
        \tr_2 \ketbra{\phi}{\psi} 
        \big)^2 \Big]\,.
    \end{align}
\end{lemma}


We now prove Theorems~\ref{thm:thmA} and~\ref{thm:thmB}.
First we show the operator inequalities 
of Theorem~\ref{thm:thmB}. 
From these, all but one of the new 
linear entropy inequalities in Theorem~\ref{thm:thmA} follow, with the remaining linear entropy inequality 
derived separately.
Finally, we show that no further linear inequalities for the linear entropy holds.

\section{Proof of Theorem~\ref{thm:thmB}}
\label{sec:proofB}
\thmops*

\begin{proof}
Let us first show Eqs.~\eqref{eq:opLEI31}-\eqref{eq:opLEI32}.
Recalling that $M \succeq 0$ if and only if $\tr(MN) \geq 0$ for all $N \succeq 0$, we can rewrite them 
with Eq.~\eqref{eq:multi_swap} as
the condition, that for all $\varrho,\sigma \succeq 0$,
\begin{equation}\label{eq:ineqs_under_trace}
    \tr\big[X (\varrho \ot \sigma )\big] \ge 0\,,
    \quad X \in \{U,V,W\}\,,
\end{equation}
where
\begin{align}\label{eq:AB}
    U &= \one + \swap_1 + \swap_2 + \swap_3 - \swap_{12} - \swap_{13}  - \swap_{23} - \swap_{123}\,, \nn\\
    V &= \one + \swap_1 + \swap_2 - \swap_3 - \swap_{12} - \swap_{13}  - \swap_{23} + \swap_{123}\,, \nn\\
    W &= \one + 2 \swap_1 
    - \swap_{12} - \swap_{13} - \swap_{23}\,.
\end{align}
Now note that the expressions in Eq.~\eqref{eq:ineqs_under_trace}
are multilinear. 
Thus they hold if and only if for all (normalized) pure states $\psi = \dyad{\psi}$ and $\eta = \dyad{\eta}$,  
\begin{align}
    \alpha(\psi,\eta) &= \tr\big[U (\psi \ot \eta )\big] \geq 0\,,\nn\\
    \beta(\psi,\eta) &= \tr\big[V (\psi \ot \eta )\big] \geq 0\,,\nn\\
    \gamma(\psi,\eta) &= \tr\big[W (\psi \ot \eta )\big] \geq 0\,.
\end{align}

\noindent {\bf Proof of Eq.~\eqref{eq:opLEI31}:}
Note that $U$ can also 
be written as~\footnote{
 This is not entirely obvious. In particular, $(\one - \swap_1 \swap_2 \swap_3) \neq (\one - \AAA_1 \AAA_2 \AAA_3)$!},
\begin{align}
    U
    &=     
    4\AAA \big(\one    -2 \AAA_1 \AAA_2 \AAA_3\big) 
    = 4\AAA \big(\one -2 \AAA_1 \AAA_2 \AAA_3\big) \AAA\,,
\end{align}
where we used $\AAA^2 = \AAA$ and the fact that all $\swap_i$ commute.
Then
\begin{align}\label{eq:alpha_sandwich}
    \alpha(\psi,\eta)&=
    4  \bra{\phi}
    \big(\one-2\AAA_1 \AAA_2 \AAA_3\big)
    \ket{\phi}\,,
    \\
    \ket{\phi} &= \AAA \big(\ket{\psi} \ot \ket{\eta}\big)
= \tfrac{1}{2}\big(\ket{\psi} \ot \ket{\eta} - \ket{\eta} \ot \ket{\psi}\big)\,. \nn
\end{align}
But $\ket{\phi}$ is a subnormalized state with Schmidt rank 
at most {\it two}. 
Thus it suffices to prove Eq.~\eqref{eq:alpha_sandwich}
for all pure states of Schmidt rank $\leq 2$.
Let us use
\begin{equation}
    \AAA_1 \AAA_2 \SSS_3 = \AAA_1 \AAA_2  (\one - \AAA_3) \succeq 0\,.
\end{equation}
By Lemma~\ref{lem:R2}, then 
$\alpha(\psi,\eta)\ge0$. This proves Eq.~\eqref{eq:opLEI31}.

\smallskip
\noindent {\bf Proof of Eq.~\eqref{eq:opLEI32}:}
Write $V$ of Eq.~\eqref{eq:AB} as,
\begin{align}
V&=4 (\one - 2 \AAA_1 \AAA_2) \AAA_3\,.
\end{align}
Consider the expansion of $\AAA_3$ above, 
\begin{align}
\AAA_3=\frac{1}{4}\sum\limits_{ij}\big(\ket{ij}-\ket{ji}\big)\big(\bra{ij}-\bra{ji}\big)\, ,
\end{align}
Then we can write
\begin{align}\label{eq:beta}
    \beta(\psi,\eta)&=
    4\big(\bra{\psi}\otimes\bra{\eta}\big)
    \big(\one - 2 \AAA_1 \AAA_2 \big)\AAA_3
    \big(\ket{\psi}\otimes\ket{\eta}\big)\nn\\
    &=4\sum\limits_{i,j}
    \bra{\varphi_{ij}}
    \big(\one - 2 \AAA_1 \AAA_2 \big) \ket{\varphi_{ij}}\,,
    \\
    \ket{\varphi_{ij}}
    &= \frac{1}{2}\big(\one\otimes(\bra{ij}-\bra{ji})\big) \ket{\psi} \otimes \ket{\eta}\,.
\end{align}
Here $\ket{\varphi_{ij}}$
is a subnormalized state
of Schmidt rank at most two.
By Lemma~\ref{lem:R2}, each term in the sum of Eq.~\eqref{eq:beta} is non-negative
and thus $\beta(\psi,\eta)\ge0$. This proves Eq.~\eqref{eq:opLEI32}.

\smallskip
\noindent {\bf Proof of Eq.~\eqref{eq:opLEI33}:}
Denote $M= \ketbra{\psi}{\eta}$. By the first relation of Lemma~\ref{lem:JS}, the following holds,
\begin{align}
    \tr[\swap_1    (\psi \ot \eta)] &= \| M_{23} \|_2^2\,,    \\
    \tr[\swap_{12} (\psi \ot \eta)] &= \| M_{3} \|_2^2\,, \\
    \tr[\swap_{13} (\psi \ot \eta)] &= \| M_{2} \|_2^2\,, \\
    \tr[\swap_{23} (\psi \ot \eta)] &= \| M_{1} \|_2^2\,,
\end{align}
Thus the inequality~\eqref{eq:opLEI33} is equivalent to,
\begin{equation}
    \|M_{1}\|_2^2 +
    \|M_{2}\|_2^2 +
    \|M_{3}\|_2^2
    \leq 1 + 2 \|M_{23}\|_2^2\,.
\end{equation}

To show this holds, we combine three inequalities.
First, apply Corollary~\ref{cor:A} to $M_{23} = \tr_1(M)$,
\begin{equation}\label{eq:lem5_start_ineq}
    \|M_2\|_2^2 + \|M_3\|_2^2 \leq \|M_{23}\|_2^2 + \|M_{23}\|_1^2\,.
\end{equation}
Second, consider the last term $\|M_{23}\|_1^2$.
The one-norm can be expressed as an optimization over unitaries~\cite{Bhatia97},
\begin{align}\label{eq:maxU}
\|M_{23}\|_1^2 &= \max_{U \in \mathcal{U}} \big|\tr(UM_{23})\big|^2 \nn\\
&= \max_{U \in \mathcal{U}} \big|\! \tr\big[  ( \one_1 \ot U) M  \big] \!\big|^2 \nn\\
&= \max_{U \in \mathcal{U}} \big|\! \bra{\eta}( \one_1 \ot U) \ket{\psi} \!\big|^2\,.
\end{align}
By Uhlmann's theorem~\cite{UHLMANN1976273}, one has for all $\varrho, \sigma$
that
\begin{equation}
    \mathcal F(\varrho,\sigma) = \max_{\ket{v},\ket{w}} |\!\braket{v}{w}\!|^2\,,
\end{equation}
where $\ket{v},\ket{w}$ 
ranges over all purifications of 
$\varrho, \sigma$.

Now note that in Eq.~\eqref{eq:maxU},
$\ket{\eta}$ and $(\one_1 \ot U^*) \ket{\psi}$, with $U^*$ 
the unitary that achieves equality, are purifications of 
$\eta_1 = \tr_{23}\dyad{\eta}$ 
and 
$\psi_1 = \tr_{23}\dyad{\psi}$ 
respectively.
Thus 
\begin{equation}\label{eq:fid_M23}
    \|M_{23}\|_1^2 = \big| \bra{\eta}(\one_1\otimes U^*) \ket{
    \psi} \big|^2\leq\mathcal F(\psi_1,\eta_1)\,.
\end{equation}
Lemma~\ref{lem:SF} upper bounds the RHS by
\begin{align}
    \mathcal{F}(\psi_1,\eta_1)
    &\leq \tr(\psi_1 \eta_1) + \sqrt{
    (1-\tr(\psi_1^2))
    (1-\tr(\eta_1^2))} \nn\\
    &= \|M_{23}\|_2^2 + \sqrt{
    (1-\|\psi_1\|_2^2)
    (1-\|\eta_1\|_2^2)
    }\,. \label{eq:fid_M23_super}
    \end{align}

Third, note that (again with Lemma~\ref{lem:JS})
\begin{align}\label{eq:finalCS}
&\|M_1\|_2^2 = \tr(\psi_{23} \eta_{23}) \\
&\leq \sqrt{\tr(\psi_{23}^2) \tr(\eta_{23}^2)}
= \sqrt{\tr(\psi_{1}^2)\tr(\eta_{1}^2)}
= \sqrt{\|\psi_1\|_2^2 \|\eta_1\|_2^2}\,, \nn
\end{align}
where we used the fact that the purities of a pure state are equal on complementary partitions.

Combining Eqs.~\eqref{eq:lem5_start_ineq}, 
\eqref{eq:fid_M23}, 
\eqref{eq:fid_M23_super},
\eqref{eq:finalCS}
yields
\begin{align}
    &
    \|M_1\|_2^2 + \|M_{2}\|_2^2 + \|M_{3}\|_2^2 
    \nn\\
    &\leq 
    2\|M_{23}\|_2^2 
    +\sqrt{\|\psi_1\|_2^2 \|\eta_1\|_2^2}
    + \sqrt{
    (1-\|\psi_1\|_2^2)
    (1-\|\eta_1\|_2^2)
    } \nn\\
    &\leq 2\|M_{23}\|_2^2 + 1\,.
\end{align}
where in the second last and last inequality we used Cauchy-Schwarz for the trace inner product
and the vectors
$(\sqrt{1-a}, \sqrt{a})$ $(\sqrt{1-b}, \sqrt{b})$
with $a=\|\psi_1\|_2^2$, $b=\|\eta_1\|_2^2$.
This ends the proof.
\end{proof}

\begin{figure}[tbp]
    \includegraphics[width=0.45\textwidth]{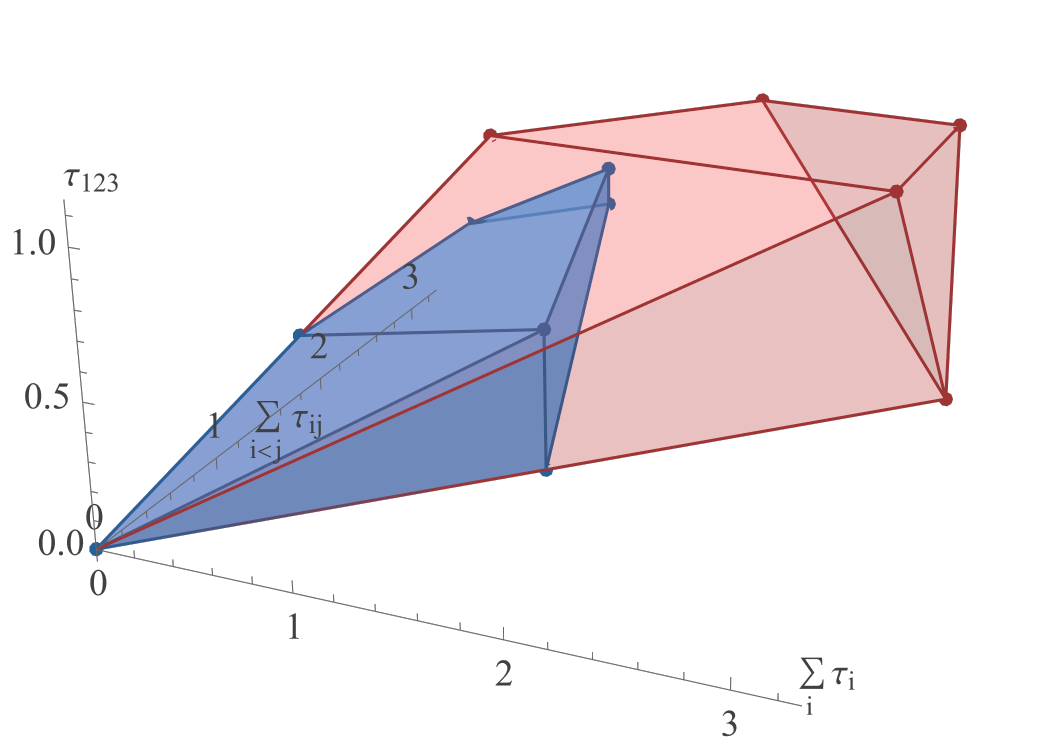}
    \caption{
    The symmetrized linear entropy polytope. The polytope for qubits according to Ref.~\cite{WyderkaGuhne20} is shown in blue. 
    In red the polytope $\mathfrak{L}_3$ for quantum states of arbitrary dimensions.
    } \label{fig:symmetric_inequalities}
\end{figure}

\section{Proof of Theorem~\ref{thm:thmA}}
\label{sec:proofA}

\thmscalar*
\begin{proof}
    We proceed in four steps. 
    First, we obtain scalar inequalities that are 
    induced by the three operator inequalities of Theorem~\ref{thm:thmB}. 
    Second, we derive Eq.~\eqref{LEI3conj4} separately. 
    Third, we show that the Eqs.~\eqref{LEI3conj1}--\eqref{LEI3conj4} and~\eqref{LEI31}--\eqref{LEI33}, together with $\tau\le1$ completely characterize $\mathfrak{L}_3$.
    Fourth, we show that none of these inequalities is redundant in the description.
    
\smallskip
\noindent {\bf Step 1, Induced inequalities:}
Subtracting the LHS from the RHS of Eqs.~\eqref{eq:opLEI31}--\eqref{eq:opLEI33} yields the positive semidefinite operators,
\begin{align}
\one+\varrho_1+\varrho_2+\varrho_3-\varrho_{12}-\varrho_{13}-\varrho_{23}-\varrho_{123} 
&\succeq 0\,,\\
\one+\varrho_1+\varrho_2+\varrho_{123}-\varrho_{3}-\varrho_{12}-\varrho_{13}-\varrho_{23} 
&\succeq 0\,,\\
\one+2\varrho_1-\varrho_{12}-\varrho_{13}-\varrho_{23}
&\succeq 0\,.
\end{align}
Multiplying with $\varrho$ and taking the trace gives~\eqref{LEI3conj1}--\eqref{LEI3conj3}.

\smallskip
\noindent{\bf Step 2, Fourth inequality:}
We obtain Eq.~\eqref{LEI3conj4} by purification.
This works in the following way:
purify $\varrho_{123}$ to a four-partite state $\ket{\psi_{1234}}$, for which the purities of complementary subsystems are equal.
Rewriting Eq.~\eqref{LEI3conj3},
\begin{align}
    2\tau_{234}\le \tau_{34}+\tau_{24}+\tau_{23}\,,
\end{align}
and relabelling $4\rightarrow1$ yields Eq.~\eqref{LEI3conj4}.

\smallskip
\noindent{\bf Step 3, Completeness:}
Since the linear entropy is bounded $0\le\tau\le1$, the entropic set is inside the unit cube, as well as its convex hull $\mathfrak{L}_n\subset[0,1]^{2^n-1}$. 
Each linear inequality defines a halfspace of vectors that satisfy the inequality.
The intersection of the unit cube with a finite set of halfspaces is a (convex) polytope.
The inequalities Eqs.~\eqref{LEI3conj1}--\eqref{LEI3conj4} and Eqs.~\eqref{LEI31}--\eqref{LEI33} and their permutations, intersected with the unit cube, define a polytope with 15 vertices. Every resulting vertex is in $\bar{\mathcal{T}}_3$, that is, there exists a sequence of quantum states, whose entropy vectors approach the vertex, see Appendix~\ref{app:completion} for the explicit construction.
This shows that the description of $\mathfrak{L}_3$ is complete.
A symmetrized version of the polytop $\mathfrak{L}_3$ is shown in Fig.~\ref{fig:symmetric_inequalities}, together with the qubit constraints found in Ref.~\cite{WyderkaGuhne20}.

\smallskip
\noindent{\bf Step 4, minimality:}
The entropy polytope is described by 15 vertices. A dual description results in 22 linear inequalities, that are either of the form $\tau_x\le1$ or an instance of Eqs.~\eqref{LEI3conj1}--\eqref{LEI3conj4} or Eqs.~\eqref{LEI31}--\eqref{LEI33}. Instances of all 7 inequalities appear, which shows that no inequality is redundant.
This ends the proof.
\end{proof}


\section{Outlook}

It is, in our view, surprising that the convex hull of the linear entropy set $\mathfrak{L}_3$
is a polytope that admits such a simple description in terms of linear inequalities.
Whether or not such property will be true for more parties is unclear yet.
It would be desirable to have a unifying method for obtaining the set of all inequalities: 
while Rains' inequalities are a systematic way to obtain exponentially many linear entropy inequalities, 
already at three-parties 
the complete description requires ad-hoc inequalities for which we do not have a similar unifying principle.

\smallskip
\noindent {\bf Contribution and Acknowledgments.}
We thank
Nicolai Friis, 
Jens Siewert, 
Norbert Schuch, 
Andreas Winter, 
and 
Nikolai Wyderka
for insightful discussions. 

\smallskip
S.M. is a recipient of an APART-MINT Fellowship of the Austrian Academy of Sciences at the Atominstitut of the Technische Universit\"at Wien.
F.H.'s research was funded in whole or in part by
the National Science Centre, Poland 2024/54/E/ST2/00451;
by the Polish National Agency for Academic Exchange under the Strategic Partnership Programme grant BNI/PST/2023/1/00013/U/00001;
by QuantERA ToDiQT~\raisebox{-0.2\height}{\includegraphics[height=\baselineskip]{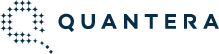}},
by the National Science Centre, Poland  2025/07/Y/ST2/00238;
by QuantERA SDPCode~\raisebox{-0.2\height}{\includegraphics[height=\baselineskip]{QUANTERA-logo-podstawowe-web.png}},
by the National Science Centre, Poland  2025/07/Y/ST2/00239;
and cofunded by the European Commission~\raisebox{-0.2\height}{\includegraphics[height=\baselineskip]{Flag_of_Europe.svg.png}}.
For the purpose of Open Access,
the authors have applied a CC-BY public copyright licence to any Author Accepted Manuscript (AAM) version arising from this submission.

\smallskip
\noindent {\bf AI statement.} Large parts of the proof of Thm~\ref{thm:thmB} have been found with Claude Opus. Claude Opus was also used to refine and proof-read the text.

\bibliography{mybib}

\newpage
\hypertarget{sec:appendix}
\appendix
\section*{Appendix}
    \renewcommand{\thesubsubsection}{\Alph{section}.\arabic{subsection}.\Roman{subsubsection}}
    \renewcommand{\thesubsection}{\Alph{section}.\arabic{subsection}}
    \renewcommand{\thesection}{\Alph{section}}
    \setcounter{equation}{0}
    \numberwithin{equation}{section}
    \setcounter{figure}{0}
    \renewcommand{\thefigure}{A.\arabic{figure}}


\section{Non-linear inequalities}~\label{app:asymptotic_inequalities}

A result by Audenaert ~\cite{Audenaert07} shows that for every bipartite state $\varrho$ and $p>1$,
\begin{align}
    1+\|\varrho\|_p\ge\|\tr_1\varrho\|_p+\|\tr_2\varrho\|_p\,,
\end{align}
with Schatten $p$-norm $\|M\|_p=(\tr M^p)^{1/p}$.
For $p=2$, this becomes 
\begin{align}
    1+\sqrt{\tr(\varrho_{12}^2)}\ge\sqrt{\tr(\varrho_1^2)}+\sqrt{\tr(\varrho_2^2)}\,.
\end{align}
and inequality~\eqref{eq:asymptotic_inequalities} follows immediately, see also Refs.~\cite{Rastegin_2011,Morelli_2024}.
For pure states the local purities of two complementary subsystems are equal. Considering the purification on a larger system, it holds that
\begin{align}\label{app:eq:asymptotic_tripartite}
    \sqrt{\tr(\varrho_{X}^2)}\ge \max\left(0,\sqrt{\tr(\varrho_Y^2)}+\sqrt{\tr(\varrho_Z^2)}-1\right)\,.
\end{align}
A straightforward calculation yields inequality~\eqref{eq:asymptotic_inequalities2}.

Conversely, every point satisfying Eq.~\eqref{app:eq:asymptotic_tripartite} for all choices of $X,Y,Z$ lies in $\bar{\mathcal T}_2$.
Consider the classical state $\sigma\in\mathcal{L}(\mathbb{C}^d)$ that is diagonal in the computational basis, with weight $w_1$ on $|00\rangle$, weight $w_2$ spread uniformly over $\{|0j\rangle\}_{j\ge1}$, weight $w_3$ spread uniformly over $\{|i0\rangle\}_{i\ge1}$, and weight $w_4$ spread uniformly over $\{|ij\rangle\}_{i,j\ge1}$, where $w_i\ge0$ and $\sum w_i=1$. Then
\begin{align}
    &\tr(\sigma_1^2)=(w_1+w_2)^2+(w_3+w_4)^2/(d-1)\,,\\
    &\tr(\sigma_2^2)=(w_1+w_3)^2+(w_2+w_4)^2/(d-1)\,,\\
    &\tr(\sigma_{12}^2)=w_1^2+(w_2^2+w_3^2)/(d-1)+w_4^2/(d-1)^2\,.
\end{align}
In the limit $d\to\infty$
\begin{align*}
    \left(\tr(\sigma_1^2),\tr(\sigma_2^2),\tr(\sigma_{12}^2)\right)\to\left((w_1+w_2)^2,\,(w_1+w_3)^2,\,w_1^2\right)\,.
\end{align*}
For appropriate weights, this reaches every point with smallest third coordinate. 
The other cases are obtained by purification with a larger system. 
\section{Entropy inequalities from Rains.}\label{app:Rains}

For $n$ parties, Eq.~\eqref{eq:rains_linent0} yields $2^n-1$ non-trivial inequalities~\cite{EltschkaHuberGuhneSiewert18}. These can be ordered into $n$ sets, where each set contains $\tbinom{n}{i}$, with $i=|T|$, different instances of the same inequality, that is, different permutations over the party labels. Thus, $n$ and $i$ identify an inequality uniquely.

The instances of Eq.~\eqref{eq:rains_linent0} for a given $n$ and $i$ are implied by the instances for $n+1$ and $i$. 
To see this, assume $\varrho^{(n+1)}=\varrho^{(n)}\otimes\sigma$ and $T=\{1,\dots,i\}$.
For such a product state it holds
\begin{align*}
    &\sum_{R\subseteq\{1,\dots,n+1\}}(-1)^{|R\cap T|}\tr\varrho_R^2\\
    &=\sum_{R\subseteq\{1,\dots,n\}}(-1)^{|R\cap T|}\left(\tr\varrho_R^2+\tr\varrho_{R\cup\{n+1\}}^2\right)\\
    &=\left(1+\tr\sigma^2\right)\sum_{R\subseteq\{1,\dots,n\}}(-1)^{|R\cap T|}\tr\varrho_R^2\ .
\end{align*}
Positivity of the expression for $n+1$ parties implies positivity for $n$ parties, which shows the first claim.
As a consequence, all inequalities for $n$ parties are made redundant from the inequalities for $n+1$ parties.

Conversely, no Rains inequality for $n+1$ parties is made redundant by an inequality of $n$ parties.
By the character formula~\eqref{eq:character}, every inequality for $n\ge2$ parties has $2^{n-1}-1$ terms with negative sign and $2^{n-1}$ terms with positive sign. 
Define the vector $v$ with entries $v_i=a$ if the corresponding entry of the inequality has a negative sign and entry $v_i=b$ for positive signs. Choose $a$ and $b$ such that $(1-2^{2-n})a\le b<(1-2^{1-n})a$. Then $v$ is ruled out by the inequality, since $(2^{n-1}-1)a>2^{n-1}b$. 
In contrast, for $m<n$ the sum of any $(2^{m-1}-1)$ entries of $v$ is smaller than the sum of any $2^{m-1}$ entries. Therefore $v$ can not be ruled out as entropic vector by any instance of Eq.~\eqref{eq:rains_linent0} with fewer than $n$ parties.

\section{Is the characterization complete?}\label{app:completion}

We now show that $\mathfrak{L}_2$ is completely defined by the Eqs.~\eqref{eq:linent_AL} and~\eqref{eq:linent_SA} and the upper bound 1. Eq.~\eqref{eq:linent_NN} becomes redundant by Eq.~\eqref{eq:linent_AL} and~\eqref{eq:linent_SA}.
The inequalities
\begin{align}
    &\tau_x\le1\\
    &\tau_x \le\tau_y+\tau_z,
\end{align}
with $x,y,z=1,2,12$ describe a polytope $\mathcal P_2$. This can be more compactly defined by $v\in\mathcal{P}_2\Leftrightarrow A_2v\le b_2$, where

\begin{align*}
    A_2=\left(
        \begin{array}{ccc}
         1 & 0 & 0 \\
         0 & 1 & 0 \\
         0 & 0 & 1 \\
         -1 & -1 & 1 \\
         -1 & 1 & -1 \\
         1 & -1 & -1
        \end{array}
        \right),
        \quad
        b_2=\left(
        \begin{array}{c}
         1 \\
         1 \\
         1 \\
         0 \\
         0 \\
         0
        \end{array}
        \right).
\end{align*}

Every polytope admits an alternative description in terms of the extremal points.
For $\mathcal{P}_2$ the extremal points are
\begin{align}
    p_0&=(0, 0, 0)\\
    p_1&=(0, 1, 1)\\
    p_2&=(1, 0, 1)\\
    p_3&=(1, 1, 0)\\
    p_4&=(1, 1, 1).
\end{align}

Define the states
\begin{align}
    &\varrho_0=|0\rangle\langle0|\\
    &\phi_{n,d}=\tfrac{1}{d}\sum_{i,j=0}^{d-1} \ket{i}^{\otimes n}\bra{j}^{\otimes n}\\
    &\mu_d=\one/d\,.
\end{align}

Then one finds
\begin{align}
    &p_0=\mathcal{T}(\varrho_0\otimes\varrho_0)\\
    &p_1=\lim_{d\rightarrow\infty}\mathcal{T}(\varrho_0\otimes \mu_d)\\
    &p_2=\lim_{d\rightarrow\infty}\mathcal{T}(\mu_d\otimes\varrho_0)\\
    &p_3=\lim_{d\rightarrow\infty}\mathcal{T}(\phi_{2,d})\\
    &p_4=\lim_{d\rightarrow\infty}\mathcal{T}(\mu_d\otimes \mu_d).
\end{align}

Since every extremal point has a corresponding state, it follows that $\mathcal{P}_2=\mathfrak{L}_2$..

For three parties we encode $\tau\le1$, Eqs.~(\ref{LEI31})-(\ref{LEI33}) and Eqs.~\eqref{LEI3conj1}--\eqref{LEI3conj4} in $A_3v_3\le b_3$ with
\[v_3=\left(
        \begin{array}{ccccccc}
            \tau_1, \tau_2, \tau_3, \tau_{12}, \tau_{13}, \tau_{23}, \tau_{123}
        \end{array}
        \right)^\top\]
and
\begin{align*}
    A_3=\left(
        \begin{array}{ccccccc}
         1 & 0 & 0 & 0 & 0 & 0 & 0 \\
         0 & 1 & 0 & 0 & 0 & 0 & 0 \\
         0 & 0 & 1 & 0 & 0 & 0 & 0 \\
         0 & 0 & 0 & 1 & 0 & 0 & 0 \\
         0 & 0 & 0 & 0 & 1 & 0 & 0 \\
         0 & 0 & 0 & 0 & 0 & 1 & 0 \\
         0 & 0 & 0 & 0 & 0 & 0 & 1 \\
         -1 & 1 & 1 & -1 & -1 & 1 & -1 \\
         1 & -1 & 1 & -1 & 1 & -1 & -1 \\
         1 & 1 & -1 & 1 & -1 & -1 & -1 \\
         -1 & -1 & 1 & 1 & -1 & -1 & 1 \\
         -1 & 1 & -1 & -1 & 1 & -1 & 1 \\
         1 & -1 & -1 & -1 & -1 & 1 & 1 \\
         -1 & -1 & -1 & 1 & 1 & 1 & -1 \\
         1 & 1 & 1 & -1 & -1 & -1 & -1 \\
         1 & 1 & -1 & -1 & -1 & -1 & 1 \\
         1 & -1 & 1 & -1 & -1 & -1 & 1 \\
         -1 & 1 & 1 & -1 & -1 & -1 & 1 \\
         2 & 0 & 0 & -1 & -1 & -1 & 0 \\
         0 & 2 & 0 & -1 & -1 & -1 & 0 \\
         0 & 0 & 2 & -1 & -1 & -1 & 0 \\
         0 & 0 & 0 & -1 & -1 & -1 & 2
        \end{array}
        \right),
        \quad
        b_3=\left(
        \begin{array}{c}
         1 \\
         1 \\
         1 \\
         1 \\
         1 \\
         1 \\
         1 \\
         0 \\
         0 \\
         0 \\
         0 \\
         0 \\
         0 \\
         0 \\
         0 \\
         0 \\
         0 \\
         0 \\
         0 \\
         0 \\
         0 \\
         0
        \end{array}
        \right).
\end{align*}

This defines a polytope $\mathcal{P}_3$ with 15 vertices.
All 15 turn out to be valid entropy vectors:
\begin{align*}
    &(0, 0, 0, 0, 0, 0, 0)= \mathcal{T}(\varrho_0\otimes\varrho_0\otimes\varrho_0)\\
    &(0, 0, 1, 0, 1, 1, 1)=\lim_{d\rightarrow\infty}\mathcal{T}(\varrho_0\otimes\varrho_0\otimes \mu_d)\\
    &(0, 1, 0, 1, 0, 1, 1)=\lim_{d\rightarrow\infty}\mathcal{T}(\varrho_0\otimes \mu_d\otimes\varrho_0)\\
    &(1, 0, 0, 1, 1, 0, 1)=\lim_{d\rightarrow\infty}\mathcal{T}(\mu_d\otimes\varrho_0\otimes\varrho_0)\\
    &(1, 1, 1, 1, 1, 1, 1)=\lim_{d\rightarrow\infty}\mathcal{T}(\mu_d\otimes \mu_d\otimes \mu_d)\\
    &(1, 1, 0, 1, 1, 1, 1)=\lim_{d\rightarrow\infty}\mathcal{T}(\mu_d\otimes \mu_d\otimes\varrho_0)\\
    &(1, 0, 1, 1, 1, 1, 1)=\lim_{d\rightarrow\infty}\mathcal{T}(\mu_d\otimes\varrho_0\otimes \mu_d)\\
    &(0, 1, 1, 1, 1, 1, 1)=\lim_{d\rightarrow\infty}\mathcal{T}(\varrho_0\otimes \mu_d\otimes \mu_d)\\
    &(1, 1, 1, 1, 1, 1, 0)=\lim_{d\rightarrow\infty}\mathcal{T}(\phi_{3,d})\\
    &(1, 1, 0, 0, 1, 1, 0)=\lim_{d\rightarrow\infty}\mathcal{T}(\phi_{2,d}\otimes\varrho_0)\\
    &(1, 0, 1, 1, 0, 1, 0)=\lim_{d\rightarrow\infty}\mathcal{T}(\phi_{2,d}^{1,3}\otimes\varrho_0)\\
    &(0, 1, 1, 1, 1, 0, 0)=\lim_{d\rightarrow\infty}\mathcal{T}(\varrho_0\otimes\phi_{2,d})\\
    &(1, 1, 1, 0, 1, 1, 1)=\lim_{d\rightarrow\infty}\mathcal{T}(\phi_{2,d}\otimes \mu_d)\\
    &(1, 1, 1, 1, 0, 1, 1)=\lim_{d\rightarrow\infty}\mathcal{T}(\phi_{2,d}(1,3)\otimes \mu_d)\\
    &(1, 1, 1, 1, 1, 0, 1)=\lim_{d\rightarrow\infty}\mathcal{T}(\mu_d\otimes\phi_{2,d})\,.
\end{align*}

\end{document}